# Automated Platelet Subpopulation Analysis Using Deep Learning and Stability-Aware Clustering: Preliminary Study in Hemodialysis Patients

Michael Selasi DZAMESI-FIAGBENU[1,2,3,4], Aras YURTMAN[1], Mandy DEGASPERI[3], Alexandre ROUSSEAU[3], Anh HO[5], Serge TREILLE[5], Bernard GOSSELIN[4], Anne-Sophie BRIDOUX[1*], and Karim ZOUAOUI BOUDJELTIA[3*]

[1]A.I MedTech Group, Artificial Intelligence Department, Multitel Innovation Centre, Mons, Belgium
[2]Euro-Multitel S.A, Mons, Belgium
[3]Laboratory of Experimental Medicine (ULB222), Faculty of Medicine, Universite libre de Bruxelles, Centre Hospitalier Universitaire de Charleroi, Montigny-le-Tilleul, Belgium
[4]ISIA Lab, Faculty of Engineering, University of Mons, Mons, Belgium
[5]Nephrology Department, HUmani - CHU Charleroi-Chimay, Charleroi, Belgium
[*]Equally supervised this work

# Abstract

Structural abnormalities of platelets, visible in microscopy images, could serve as biomarkers. Existing studies quantify such abnormalities with automated image analysis, but treat each subject’s platelets as a single population, which may hide clinically relevant differences confined to subpopulations. To address this, we present a new stability-aware framework that discovers platelet subpopulations in phase-contrast microscopy images without using the diagnosis. The framework segments platelets using deep learning, extracts their morphological and textural features, and clusters them into subpopulations with k-means and Leiden algorithms. Unlike common clustering practice, which often chooses hyperparameters arbitrarily, the framework selects the clustering granularity systematically to maximize clustering quality and stability, and evaluates its finding on unseen subjects through circular cross-validation. Applied to 18 hemodialysis patients and 18 healthy volunteers, low-granularity clustering (k-means, $k = 2$) yields subpopulation proportions that differ significantly between the groups in most test sets. High-granularity clustering (k-means, $k = 8$; Leiden, $r = 0.6$) reveals features that discriminate the groups only within subpopulations. Subpopulation-level analysis therefore reveals differences that are missed when each subject’s platelets are treated as a single population, supporting its use in biomarker discovery.

**Keywords:** platelet morphology, hemodialysis, unsupervised clustering, cross-validation, deep learning segmentation, biomarker discovery

# 1 Introduction

Platelets, or thrombocytes, are small, anucleate blood components that play a role in hemostasis and thrombosis. Beyond their involvement in clot formation, alterations in platelet morphology and function are increasingly recognized as biomarkers of systemic diseases, including cardiovascular disorders, diabetes, and chronic kidney disease (CKD).[1–3] In the context of CKD, activated platelets are associated with chronic inflammation, endothelial dysfunction, and renal fibrosis, emphasizing their role in disease progression.[4] Hemodialysis is a common renal replacement therapy for end-stage kidney disease. In patients undergoing it, platelets often exhibit significant morphological and functional abnormalities due to both the underlying disease and to repeated exposure to extracorporeal circulation systems.[5] These procedures lead to platelet exhaustion and alter granular density, visibly affecting their morphological aspects in blood smears.[6]

Microscopic examination of blood smears remains one of the most direct methods for assessing platelet morphology. However, traditional analysis relies heavily on visual interpretation of microscopic images, which is labor-intensive, subjective, and prone to inter-observer variability. These limitations highlight the need for automated, objective image analysis tools capable of characterizing platelet features with high precision and throughput.

Advances in computer vision have improved automated hematological image analysis. Convolutional neural networks have been applied to segment individual platelets from differential interference contrast and brightfield microscopy, supporting quantification of platelet spreading and downstream morphological analysis,[7–9] and to detect and track platelets during thrombus formation in vivo and in streaming images.[10, 11] In clinical research, quantitative phase imaging has been used to identify platelet aggregates associated with COVID-19 severity,[12] and deep learning-based three-dimensional electron microscopy images has revealed altered organelle packing in platelets from COVID-19 patients.[13] These studies establish that automated image analysis can extract reliable platelet measurements from microscopy.

Beyond image-based approaches, high-dimensional single-cell profiling has also highlighted the clinical relevance of platelet heterogeneity. Gu et al.[14] used single-cell mass cytometry to characterize platelet functional phenotypes in infants with congenital heart disease and identified disease-associated alterations in distinct platelet subpopulations discovered through clustering. Their findings support the concept that measurements made on all the platelets of an individual together (population level) may conceal clinically relevant phenotypes of distinct platelet types within that individual (subpopulations). This concern has been raised specifically for hemodialysis patients, where platelets are commonly analyzed as a bulk population, with each patient summarized by a single value per parameter (e.g., a mean or median). Such summaries can mask differences in how platelet characteristics are distributed within a patient. The variation in platelet reactivity among these patients has been proposed to reflect differing distributions of platelet subpopulations.[15, 16] Mass cytometry primarily captures molecular and functional marker expression, whereas microscopy-based analysis can provide complementary information on platelet morphology and texture. Existing automated platelet image-analysis pipelines, however, rarely exploit this complementary information at the subpopulation level, focusing instead on feature extraction[7–9] or on supervised analyses that use the subject’s condition as the label.[12, 13, 17] This focus often inadvertently masks subtle, localized morphological and textural differences and so fails to identify distinct platelet subpopulations that may respond differently to mechanical or pathological stress.

To discover these subpopulations, unsupervised clustering could be used; however, it suffers from two drawbacks. First, the selection of clustering hyperparameters, including those that determine granularity (whether the clustering produces a few large clusters or many small ones), is frequently left to default values or chosen arbitrarily, causing substantial variations in how cells are partitioned. As a result, the clusters can change substantially with these choices and may fail to capture intrinsic data structures, as observed in highly multiplexed tissue imaging[18] and single-cell RNA-sequencing data.[19] Second, clustering results are commonly reported without assessing their stability across different patients or dataset splits, leaving the models vulnerable to subject-level bias and limiting their generalizability to newly collected clinical data.[20, 21]

Several methods have been proposed in single-cell transcriptomics to select the clustering granularity systematically rather than arbitrarily, typically by assessing the stability of the clustering across subsampled datasets or repeated runs. The method chooseR [22] selects the resolution by evaluating the robustness of the clustering across subsampled datasets, MultiK [23] estimates the number of clusters through consensus clustering across multiple resolutions, and scICE [24] evaluates the consistency of cluster labels across repeated runs. These methods determine clustering granularity primarily by optimizing robustness or consistency of the resulting partitions rather than by explicitly evaluating the composition or interpretability of the resulting clusters. The method scPipeline [25] addresses this by selecting the resolution according to the specificity of cluster marker genes, which requires molecular markers that are not available for morphological and textural descriptors. More generally, all four methods were developed for single-cell transcriptomic datasets, where clusters are commonly interpreted in relation to known or expected cellular identities. Such biological references are generally unavailable when clustering morphological and textural descriptors extracted from microscopic images.

The two lines of work therefore leave a combined gap: image-based studies measure platelet morphology reliably but do not resolve subpopulations, whereas methods that resolve subpopulations rely on molecular information unavailable from images. Consequently, no existing approach discovers platelet subpopulations from microscopy images with a principled choice of granularity and demonstrated stability across subjects. It therefore remains unclear whether morphological or textural differences between patients and controls reflect genuine subpopulations or are artifacts arising either from the clustering or from individual subjects.

To address this gap, we propose a new methodology for discovering platelet subpopulations in phase-contrast microscopy images and comparing them between two groups. Individual platelets are segmented from heterogeneous blood smears, described by morphological and textural features, and grouped into subpopulations by unsupervised clustering within a cross-validation framework; the groups, healthy volunteers and patients undergoing hemodialysis, are then compared within each subpopulation. The full workflow is described in Section 2. The new contributions of this work are as follows:

1. A clustering framework with automated hyperparameter selection to maximize the clustering quality or stability across data splits.
2. Parsimonious Multi-Criteria Resolution Selection (PMCRS), a framework that selects the resolution hyperparameter of Leiden clustering from the modularity and the sizes of the resulting clusters, favoring substantial clusters over fragmentation into tiny communities.
3. A demonstration that the clustering granularity determines whether the differences between the two groups are detected in the subpopulation composition or in the individual morphological and textural features.
4. A subpopulation-level analysis that reveals localized morphological and textural differences between the two groups, several of which are not detected when all platelets are analyzed together without clustering, confirmed by repeating the analysis with randomly shuffled group labels.

# 2 Materials and Methods

The proposed workflow, as depicted in Figure 1, starts with extracting individual platelets in heterogeneous blood smears by using a Mask Scoring R-CNN [26] instance segmentation model that is trained on an independent dataset of manually annotated platelet images. A total of 57 morphological and textural features are subsequently extracted from each platelet. The dimensionality of these features is then reduced, and the platelets are grouped into subpopulations by unsupervised clustering. Both steps are performed within a circular cross-validation framework, which mitigates subject-level bias by learning the clusters on one group of subjects and testing them on the remaining subjects. Two clustering methods, k-means and Leiden, are compared, where the hyperparameters that determine the granularity of clusters are selected in two alternative ways: (i) to maximize the clustering quality, which is measured by unsupervised metrics, and (ii) to maximize the stability of the clustering across the cross-validation splits, ensuring generalizability to newly collected data. Finally, platelets in each subpopulation are statistically analyzed to identify features that differ significantly between the two groups, namely, healthy volunteers and patients undergoing hemodialysis.

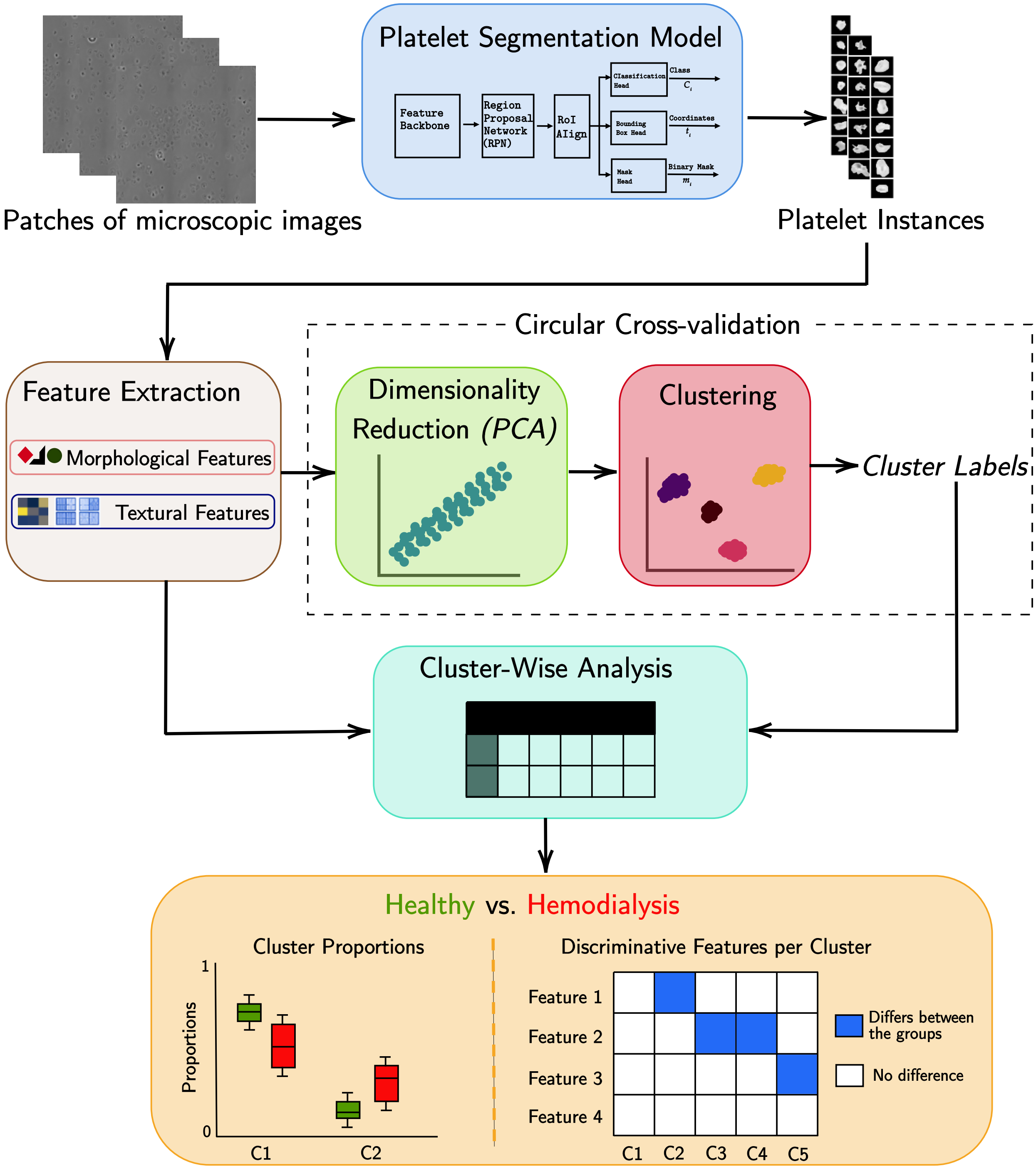

*Figure 1: Overview of our proposed methodology for the automated analysis of blood platelets. Patches from high-resolution microscopic images are processed using a deep-learning based instance segmentation model to segment individual platelets. From each segmented platelet, 57 textural and morphological features are extracted. Within circular cross-validation, dimensionality reduction and unsupervised clustering are applied to identify platelet sub-populations. Finally, the cluster-wise analysis compares healthy volunteers and hemodialysis patients in two ways: the proportion of each subject’s platelets in each cluster, and the morphological and textural features of the platelets within each cluster. The number of clusters depends on the clustering configuration. The bottom panel illustrates both outputs schematically; the values shown are not results.*

## 2.1 Study participants, sample preparation and image acquisition

The study was approved by the Ethics Committee of CHU de Charleroi (approval no. OM008), and all subjects provided written informed consent. Platelets were prepared and imaged as follows. Whole blood was collected into citrated tubes and rested for 45 minutes at room temperature to prevent premature platelet activation. Blood was drawn into a syringe, injected through PTFE (polytetrafluoroethylene) tubing to pre-coat the inner surface, and then flowed through one channel of a four-channel PMMA (Polymethyl Methacrylate) microfluidic chip ($55.8 \times 1.0 \times 0.2$ mm) at 4.20 mL $h^{-1}$ for 90 seconds, replicating a shear rate of 200 $s^{-1}$. The channel was then washed with HBSS (Hanks' Balanced Salt Solution) to remove red blood cells and incubated for 30 minutes at room temperature to allow adhered platelets to spread. The full protocol, including consumables and flow parameters, is given in Supporting Information, Section 1.

After the 30-minute spreading period, the channels were observed, and the images used for segmentation, counting, and platelet analysis were captured using a Nikon Eclipse Ti phase-contrast microscope (100x objective), a Nikon DS-U3 camera, and NIS-Elements AR 5.02.01 (64-bit) software, at 11072 x 8858 pixels.

Three independent datasets were derived from these acquisitions, one for training the segmentation model, one for validating the platelet counting, and one for the subpopulation analysis:

***Platelet segmentation dataset*** comprises 34 subjects, including 14 healthy volunteers. A total of 34 high-resolution microscopic images ($11072 \times 8858$ pixels) were acquired. Each image in the segmentation dataset was divided into 25 smaller patches of $2186 \times 1740$ pixels, resulting in 850 patches in total. From these, 331 patches were randomly selected and platelets in those patches were manually delineated (i.e., segmented) by multiple biologists using CVAT [27] as the annotation tool.

***Platelet counting dataset*** consists of 13 high-resolution microscopic images ($11072 \times 8858$ pixels) from 11 subjects; for one subject, three images acquired at different positions along the channel were included. The images were annotated by four human annotators: two specialists in platelet analysis, one individual with biological training but non-specialist in platelet analysis, and one individual with no biological training. Each annotator was instructed to mark visible platelets in the platelet counting dataset, without knowledge of the other annotators' counts or the model outputs.

***Platelet analysis dataset*** comprises 36 subjects: 18 hemodialysis patients and 18 healthy volunteers, each group comprising 8 men and 10 women aged 23 to over 70 years. For 5 subjects in each group, platelets from a single vial were passed through two separate flow channels, giving 46 acquisitions in total. Each channel was imaged at seven positions along its length, at 5, 10, 20, 28, 35, 45 and 50 mm from the channel inlet, yielding 322 microscopic images ($11072 \times 8858$ pixels). Each image was divided into 16 patches of size $2768 \times 2215$ pixels, giving 5,152 patches in total.

## 2.2 Platelet segmentation using instance segmentation

To accurately segment individual platelets from the microscopic images, we employed the deep-learning architecture Mask Scoring R-CNN[26] for instance segmentation. We split the annotated portion of the platelet segmentation dataset into training, validation and test sets consisting of 237, 47, and 47 patches, respectively. The Mask Scoring R-CNN model was trained on the training set with the validation set used for hyperparameter tuning and selection of the optimal model checkpoint.

To improve generalization and reduce overfitting, data augmentation was applied during training: Images were randomly resized using multi-scale sampling from predefined resolutions: (2186 × 1392), (2186 × 1461), (2186 × 1531), (2186 × 1600), (2186 × 1670), and (2186 × 1740), while preserving aspect ratio. Photometric augmentations, applied with a probability of 0.5, consisted of brightness scaling, hue and saturation variation, gamma contrast adjustment, and Gaussian blurring to simulate variability in imaging conditions. Geometric augmentations comprised random horizontal flipping (flip ratio = 0.5) and cropping to 2100 × 1300 pixels. Finally, images were normalized, padded to a size divisor of 32, and formatted for model input.

The segmentation model was implemented using MMDetection [28], initialized with pretrained weights from the Common Objects in Context (COCO) dataset, trained for 80 epochs using a Stochastic Gradient Descent (SGD) optimizer with a learning rate of 0.01. For comparison, Mask R-CNN [29] and PointRend [30] were trained under identical conditions, with the same data splits, augmentation and training schedule.

All three models were evaluated on the held-out test set (47 patches) using COCO segmentation mean Average Precision (mAP-segm) and Average Recall (AR-segm), averaged over Intersection over Union (IoU) thresholds from 0.5 to 0.95. Performance was comparable across architectures, and Mask Scoring R-CNN, used throughout this work, obtained the highest mAP-segm (0.784) and AR-segm (0.813) by a small margin (Table 1). Qualitative inspection confirmed accurate delineation of platelet boundaries, even in dense or overlapping regions, with representative examples shown in Figure 2.

| Model Architecture | mAP-segm | AR-segm |
| --- | --- | --- |
| Mask R-CNN [29] | 0.777 | 0.808 |
| PointRend [30] | 0.775 | 0.809 |
| **Mask Scoring R-CNN** [26] | **0.784** | **0.813** |

*Table 1: Instance segmentation performance on the test set of the platelet segmentation dataset (47 patches). Values are COCO segmentation mean Average Precision (mAP-segm) and Average Recall (AR-segm), averaged over Intersection over Union thresholds from 0.5 to 0.95. All models were trained on identical splits with identical augmentation and training schedules. Mask Scoring R-CNN, used throughout this work, is shown in bold.*

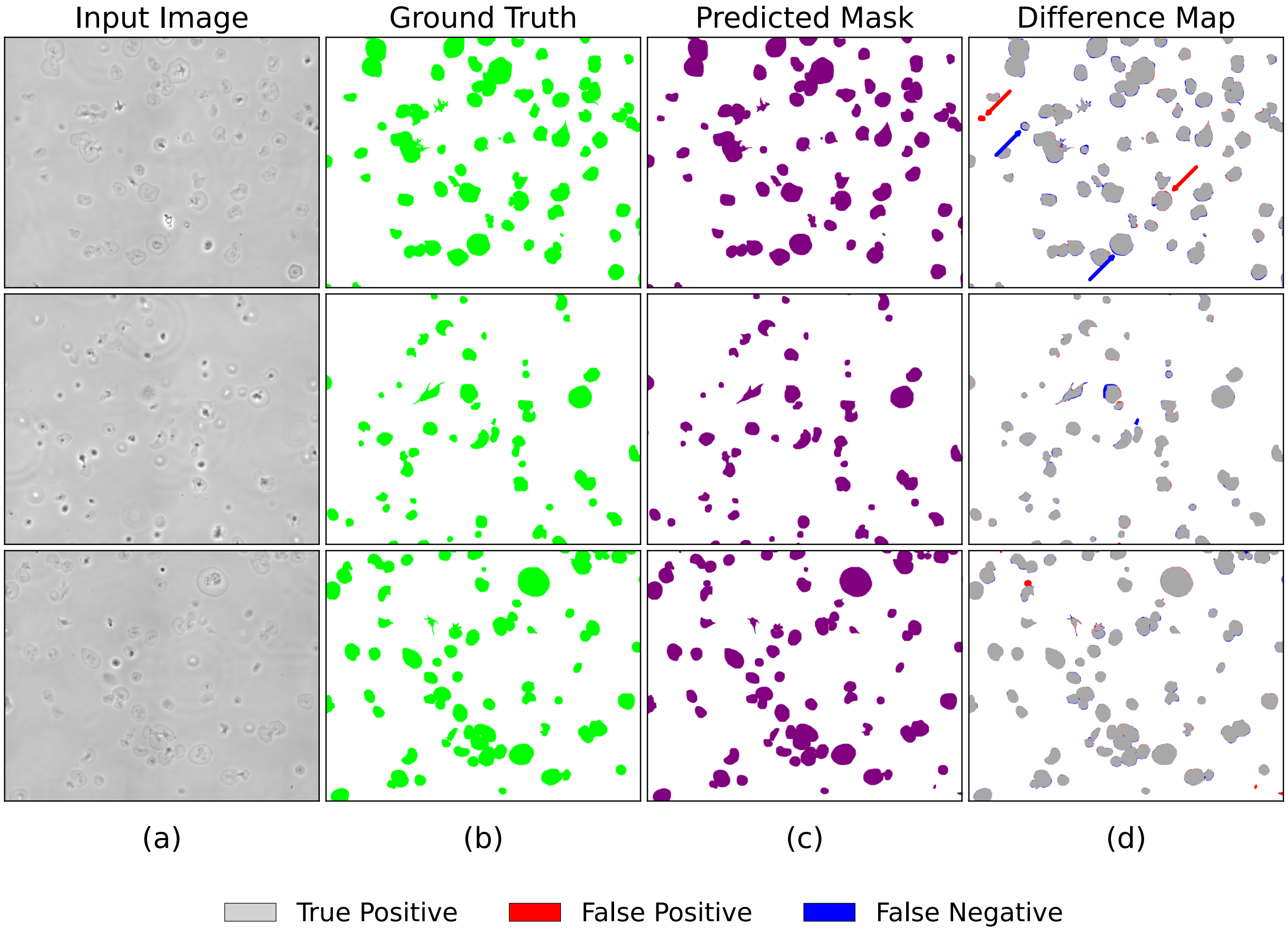

*Figure 2: Visual assessment of instance segmentation performance on representative test-set patches. **(a)** Input phase-contrast microscopy images. **(b)** Ground-truth instance masks. **(c)** Predicted instance masks generated by the segmentation model. **(d)** Difference map highlighting segmentation agreement and errors between ground-truth and predicted masks, where true positive regions, false positive regions, and false negative regions are shown in gray, red, and blue, respectively. Red and blue arrows indicate representative false positive and false negative regions, respectively.*

## 2.3 Mask reassembly and platelet counting

Segmentation was performed on image patches of the platelet counting dataset, whereas the human annotators marked platelets on the full-resolution images. Predicted patch-level instance masks were therefore reassembled into whole-image masks before counting. Two corrections were applied. First, spurious large masks, each covering several smaller predicted masks, were identified by their area and their overlap with the smaller masks and removed; they accounted for 0.9% of detected platelets. Second, platelets intersecting a patch boundary, which are segmented independently in the two adjacent patches, were reunited by scanning each boundary and merging instances separated by at most $T$ pixels. The patch boundary distance was set to $T=3$ pixels using the Kneedle algorithm,[31] at which 3.8% of instances were merged. Both procedures and their parameter sensitivity are described in Supporting Information, Section 2. Platelet counts were obtained from the reconstructed whole-image label maps as the number of distinct instance labels. Connected components of the labeled foreground were additionally used to distinguish isolated platelets, whose component contains a single label, from aggregates, whose component contains several. Across the platelet counting dataset, the automated method detected a mean of 4,280 platelets per image (range 3160–5607).

We assessed the reliability of the automated system by comparing its platelet count for every image against manual annotations. A two-way random-effects intraclass correlation coefficient (ICC2) [32] of 0.95 (95% CI: 0.87–0.98) indicated excellent agreement. As three of the images originate from the same subject at different channel positions, treating all 13 images as independent may slightly inflate this estimate.

Bland–Altman analysis[33] between each annotator and the automated method (Figure 3) gave the following, with differences computed as the manual minus the automated count and also expressed as percentages relative to the average total count. A positive bias therefore indicates that the annotator counted more platelets than the automated method. Annotator 1 had a mean bias of 107.08 platelets (2.5%; 95% limits of agreement (LoA) −584.17 to 798.32, −13.7% to +18.7%), and Annotator 2 the smallest, 71.85 platelets (1.7%; LoA −557.92 to 701.62, −13.0% to +16.4%). Annotator 3 had the largest positive bias, 251.31 platelets (5.9%; LoA −520.99 to 1023.61, −12.2% to +23.9%), and Annotator 4 had the largest negative bias, −169.31 platelets (−4.0%; LoA −541.36 to 202.75, −12.6% to +4.7%), though with the narrowest limits of agreement of the four, indicating that Annotator 4 consistently counted fewer platelets than the automated method. The limits of agreement are wide in absolute terms because platelet counts vary substantially across images; the high ICC reflects the system’s ability to rank images by count, which is compatible with image-level differences of this magnitude.

Annotators 1 and 2 (biologists with expertise in platelet analysis) showed smaller biases relative to the automated method than Annotators 3 and 4 (a biologist without platelet-specific expertise and an engineer with no biological training, respectively). For comparison, the two experts differed from one another by 35 platelets on average (0.8% of the mean count), whereas the non-specialist and non-biological annotators differed from the experts by 3.4 to 4.2% and 5.6 to 6.5%, respectively. The automated method lies within the spread observed among human annotators. Its agreement with the experts (1.7 to 2.5%) is closer than that of either non-expert annotator (3.4 to 6.5%), though it does not reach the agreement of the two experts with each other (0.8%).

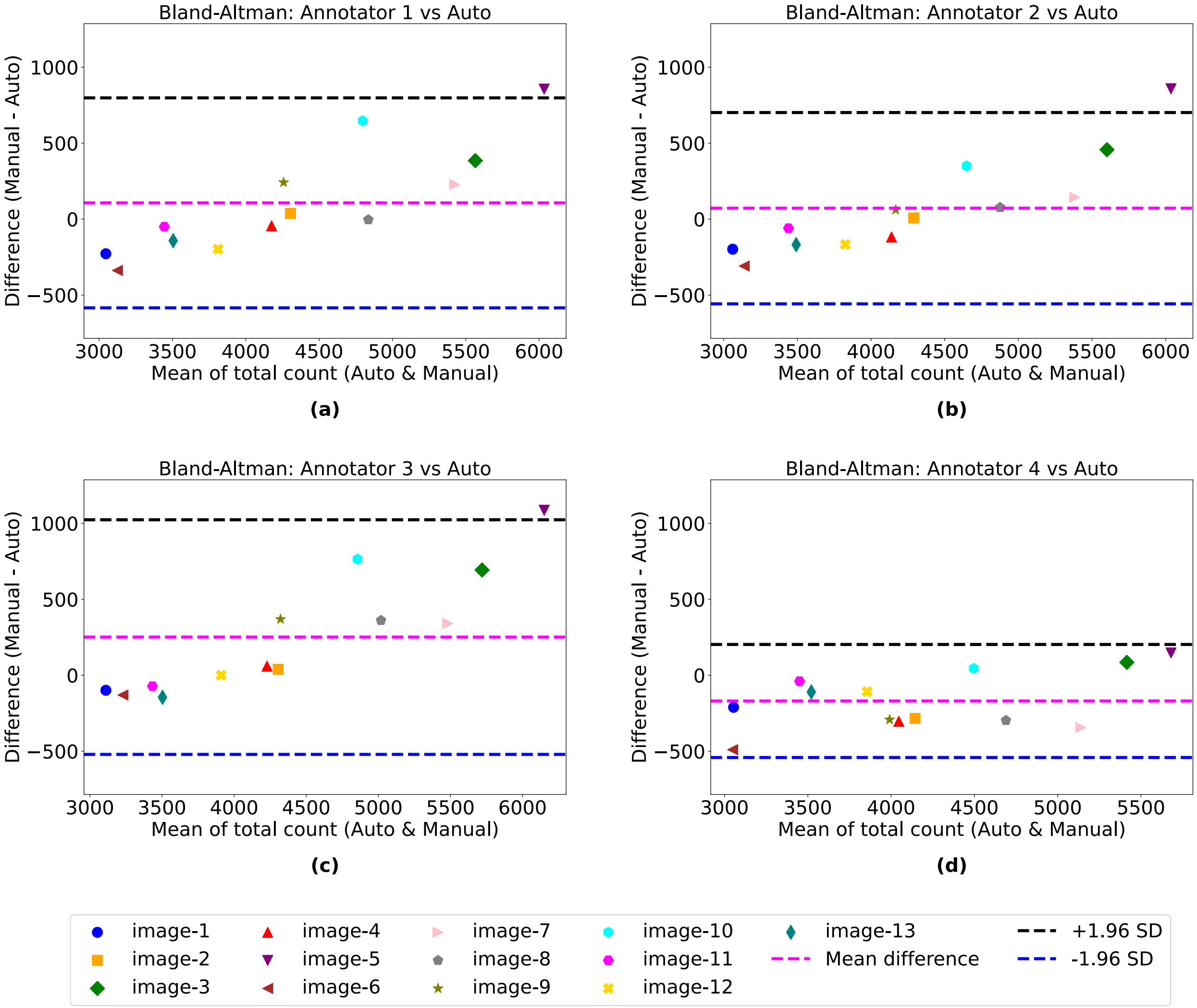

*Figure 3: Bland-Altman plots comparing the automatic method to human annotators 1–4 [**(a)–(d)**] on 13 high-resolution microscopy images from 11 subjects. Across the dataset, the automated method detected an average of approximately 4,280 platelets per image. Each point represents a high-resolution microscopic image. The purple dashed line shows the mean difference between methods; black and blue dashed lines indicate the 95% limits of agreement (±1.96 SD). The automated counts differ from the two expert annotators by less than the non-specialist annotators do, placing the method within the range of variation observed among human annotators.*

## 2.4 Feature extraction

We extracted 11 morphological and 46 textural features from every platelet discovered in the segmentation step, excluding the platelets located within 10 pixels of a patch border. When calculating textural features, each predicted platelet region was first normalized using min-max scaling.

Morphological features consist of area, perimeter, circularity, eccentricity, compactness, solidity, convexity, orientation, and rectangularity, which are widely used descriptors for quantifying object geometry in biomedical image analysis.[34] Of these, area, perimeter, circularity, and eccentricity have been used extensively in platelet morphology studies.[35] For each platelet mask, Euclidean distances from the centroid to boundary pixels were computed, forming a radial distance distribution. The variance of the normalized radial distances was used as a scale-invariant measure of shape irregularity (radial_variance), capturing deviations from circularity. In addition, asymmetry in the radial distance distribution was quantified using Pearson’s second skewness coefficient (radial_skewness).

Textural features consist of descriptors derived from Gray-Level Co-occurrence Matrix (GLCM),[36] Local Binary Patterns (LBP),[37] Gray Level Difference Statistics (GLDS),[36] Gray Level Run Length Matrix (GLRLM),[38] and Fractal Dimension Texture Analysis (FDTA),[39] incorporating Hurst coefficient-based descriptors.[40] Seven Hu moment [41] invariants are also included among the textural features; these are computed on the intensity image and describe the global spatial distribution of intensity rather than outline shape.

## 2.5 Circular Cross-Validation

To mitigate the subject-level bias, the remaining steps (dimensionality reduction, clustering, and analysis) of the proposed methodology were embedded in circular cross-validation (also referred to as circular block-resampling),[42] which generates multiple resampled splits of the platelet analysis dataset. This allows us to assess how generalizable the results are to unseen subjects, ensuring reproducibility on future datasets.

The circular cross-validation method treats the data as a circular ring, wrapping the end of the sequence to the beginning to allow for the extraction of contiguous blocks. This approach preserves within-subject dependencies while reducing subject-level bias. By utilizing a fixed, systematic set of block rotations rather than random sampling, the procedure eliminates randomness from the resampling process. For each split, data were partitioned into training and test sets, with the training set containing 11 subjects from each of the two groups and the test set containing 7, as shown in Figure 4. This process leads to 18 splits. The test set size was chosen from the theoretical requirement of the exact Mann-Whitney U test alone, before any comparison was carried out: below 6 subjects per group, $p < 0.05$ is attainable only under near-perfect separation of the two groups,[43] while gains beyond 6 are marginal.

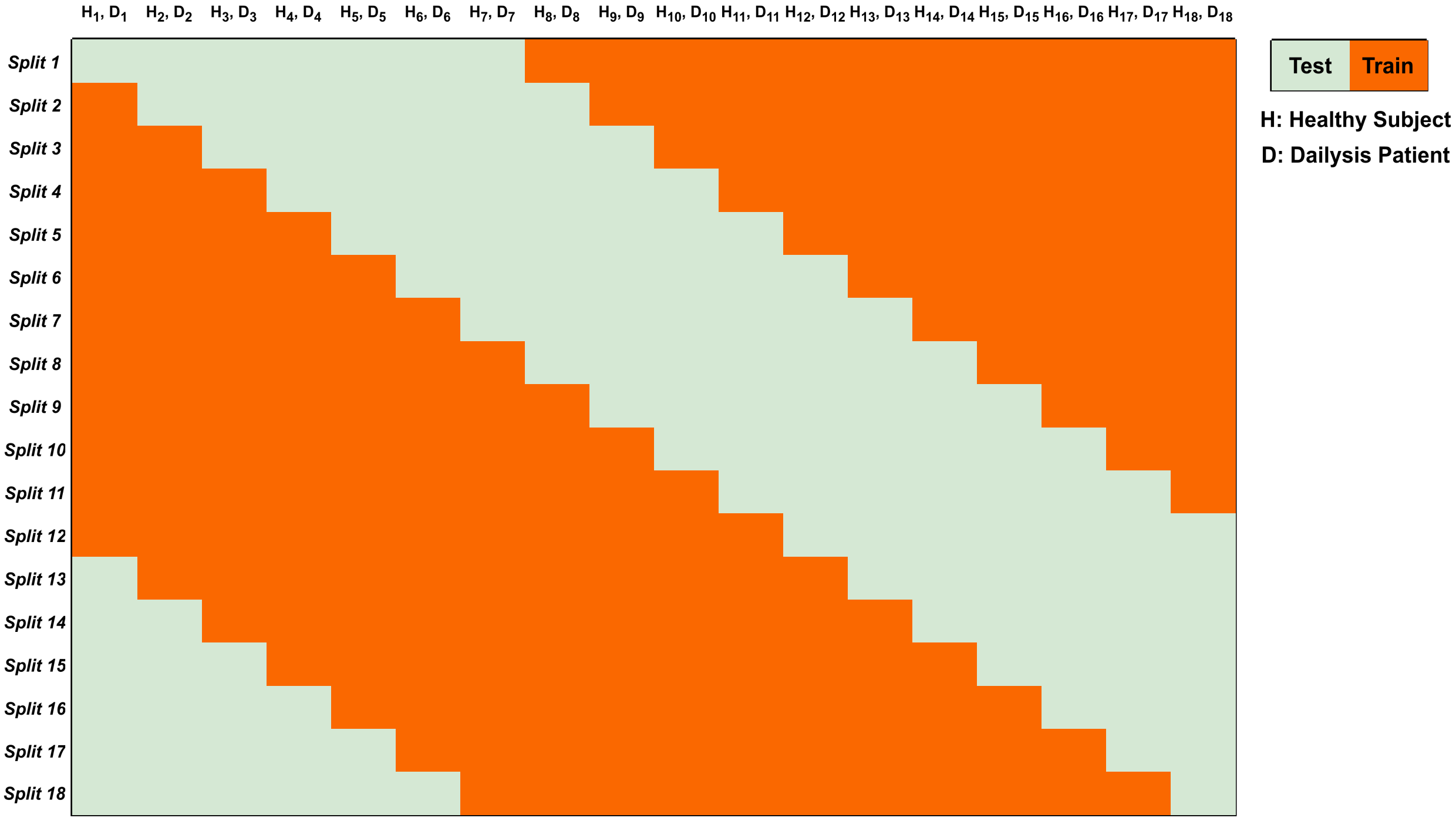

*Figure 4: Overview of the 18 circular cross-validation splits used in this study. Rows correspond to the 18 dataset splits, while columns represent the 36 subjects ($H_1$–$H_{18}$: healthy volunteers; $D_1$–$D_{18}$: hemodialysis patients). For each split, subjects assigned to the training set are shown in orange, while subjects assigned to the test set are shown in light green. Each split contains 11 healthy volunteers and 11 hemodialysis patients for training and the remaining 7 healthy and 7 hemodialysis subjects for testing. This procedure generates contiguous subject rotations, preserving within-subject dependencies while providing deterministic resampling.*

## 2.6 Dimensionality Reduction

Within the circular cross-validation, prior to clustering, dimensionality reduction was performed using Principal Component Analysis (PCA).[44] For each split, a PCA transformation was obtained from the training set only, and the number of components was selected to retain 95% of the cumulative explained variance. The transformation was then applied to both training and test sets.

## 2.7 Clustering

Following the dimensionality reduction step, unsupervised clustering was employed to investigate whether platelets exhibit naturally occurring subpopulations within the (reduced) feature space, independent of disease labels. Rather than imposing predefined categories, we perform clustering, which enables the discovery of intrinsic organizational patterns and phenotypic heterogeneity that may not be captured by population-level statistical comparisons. By identifying reproducible platelet subpopulations across resampled datasets, we assess whether specific morphological phenotypes are consistently enriched in one group relative to the other.

Clustering was performed using two alternative unsupervised approaches: k-means clustering and the Leiden algorithm[45] for graph-based community detection.

***K-means*** partitions the data into a predefined number (k) of clusters by minimizing within-cluster variance, producing approximately spherical clusters of similar scale and allowing direct control over the number of clusters.[46]

***The Leiden algorithm*** instead identifies communities of densely connected samples in a nearest-neighbor graph by optimizing modularity, a measure of how well the graph separates into densely connected communities, and therefore does not assume a particular cluster shape, which makes it suited to detecting fine-grained subpopulations in high-dimensional biological data such as single-cell transcriptomics.[47]

The two methods provide complementary perspectives: k-means emphasizes global partitioning in feature space, while Leiden captures local connectivity and heterogeneous structure.

We configure the clustering methods as follows: For k-means, centroids are initialized using the k-means++ strategy [48] to optimize the selection of initial cluster centers, ensuring faster convergence and avoiding poor local minima. For Leiden, the nearest-neighbor graph was constructed with 30 neighbors per platelet, including self-connections, so that each platelet is connected to its 29 nearest neighbors. While the neighborhood size influences graph connectivity and can therefore affect the resulting partition, the resolution parameter is the dominant control over clustering granularity.[45] We therefore selected the resolution systematically (Section 2.7.1) while holding the neighborhood size fixed. We used the “RBConfigurationVertexPartition” objective (which is based on the Reichardt–Bornholdt Potts model),[49] which identifies communities by favoring sets of platelets with more within-community connections than expected. A fixed random seed was used for both clustering methods to ensure reproducibility.

### 2.7.1 Selection of clustering hyperparameters

Both clustering methods require hyperparameters that (directly or indirectly) determine the *granularity* of clustering. Low granularity means fewer, bigger clusters that represent broader subpopulations, whereas high granularity means more clusters that are smaller and represent finer subpopulations with more specific properties. For k-means, the granularity is determined by the hyperparameter of the number of clusters (k), whereas Leiden controls the granularity through the resolution hyperparameter $r \in [0, 1]$, which determines how strict the algorithm is when deciding whether a group of connected nodes should remain one community or be split into smaller communities.

For both clustering methods, we systematically select the hyperparameters by using two different strategies: (i) a clustering quality maximization approach based on unsupervised metrics, and (ii) a stability-based approach that maximizes the consistency of the clustering across the splits. Both strategies are evaluated within the circular cross-validation framework. For each split, the quality criteria used to select the hyperparameters, namely the silhouette score[50] for k-means and the newly proposed PMCRS framework for Leiden, were computed on the training set only, so that the selected granularity does not depend on the held-out subjects. The stability criterion is evaluated on the full clustering of each split, including the assigned test instances, but uses only the agreement between partitions and never the labels of the subjects.

In the ***clustering quality maximization*** approach, hyperparameters were selected using standard clustering quality criteria suitable for the clustering method used. For k-means, the number of clusters $k \in [2,20]$ was chosen by maximizing the silhouette score, which quantifies how well each sample is matched to its assigned cluster relative to neighboring clusters.

For Leiden clustering, we propose the Parsimonious Multi-Criteria Resolution Selection (PMCRS) framework that assesses the clustering quality by combining multiple aspect of the clusters. PMCRS was designed to select a Leiden resolution that provides a useful compromise between graph-structural quality and biological interpretability. In Leiden clustering, increasing the resolution parameter $r$ can often improve or preserve graph-based quality measures by splitting the nearest-neighbor graph into progressively smaller communities. However, a partition with many small clusters is not necessarily more meaningful: very small communities may reflect local noise, outliers, or minor variations in platelet appearance, and may be difficult to interpret and less likely to be generalizable. Therefore, PMCRS does not rely on modularity alone. Instead, it first identifies a parsimonious range of resolutions around starting at the knee of the modularity curve (where further increases in resolution provide diminishing structural benefit),[51] and then selects the resolution that favors substantial, interpretable clusters while penalizing excessive fragmentation into tiny communities.

PMCRS uses modularity to identify a parsimonious search space and cluster composition metrics to select the optimal resolution within that space. Specifically, the knee point in the modularity curve is found using the Kneedle algorithm,[31, 51] which detects the point of maximum curvature in concave, increasing curves. This knee is then used to define a parsimonious search space of candidate resolutions, which are evaluated using a normalized multi-criteria score defined as:

$$S(r) = \tilde{C}(r) + \left(1 - \tilde{T}(r)\right)$$

$$\mathcal{R} = \{r \in \mathcal{G} \mid r_{knee} \leq r \leq r_{knee} + \delta\}$$

$$r^* = \underset{r \in \mathcal{R}}{\operatorname{argmax}} \; S(r)$$

where $S(r)$ denotes the multi-criteria score at resolution $r$; $\mathcal{G}$ is the set of candidate resolutions; $\tilde{C}(r)$ is the normalized proportion of substantial clusters (clusters containing at least 1% of samples); $\tilde{T}(r)$ is the normalized proportion of samples assigned to tiny clusters (that contain less than 1% of samples), both min-max normalized over $\mathcal{G}$. $\mathcal{R}$ is the parsimonious search space; $r_{knee}$ is the modularity knee; $\delta$ is the width of the search space beyond the knee; $r^*$ is the selected optimal resolution.

The value $\delta = 0.4$ corresponds to four resolution steps of size 0.1 and defines a local neighborhood beyond the knee rather than a global search. The sensitivity of the selected resolution to this and the other design choices is reported in Supporting Information, Section 3.1.

On the other hand, the ***stability-based approach*** assesses the robustness of the clustering against the selection of data. Clustering stability (i.e., consistency) across splits is evaluated. The hyperparameter value (of a clustering method) that leads to the highest stability is selected.

To evaluate the stability of clustering across the splits, for each split, we first cluster the training set (with a given clustering method and its hyperparameters), and then assign the test instances to the clusters obtained from the training set. This results in, for each split, a clustering of the entire dataset where clusters are learned from the training set. We evaluate the clustering consistency between every pair of distinct splits through the Adjusted Rand Index (ARI) score, which assesses the agreement between the two clustering results. ARI ranges from −0.5 to 1, where an ARI of 1 represents perfect agreement, 0 represents random labeling, and −0.5 represents the worst possible agreement. Finally, the clustering stability is assessed by the average ARI (and its standard deviation) over the pairs of distinct splits.

The assignment of the test instances to the clusters obtained from the training set is performed differently for every clustering method. For k-means clustering, each test sample is assigned to the nearest cluster centroid in the PCA-reduced feature space. For Leiden clustering, cluster labels were propagated to the test set using a k-nearest neighbors classifier trained on the PCA-reduced training representations, allowing consistent mapping of community assignments to unseen samples. The number of neighbors was set to 30, consistent with the initialization of the Leiden algorithm.

Although the quantitative analysis does not depend on cluster labels, consistent labeling across splits makes visual interpretation easier. Cluster labels were therefore aligned after clustering by matching the cluster centroids of each split to those of a reference split using the Hungarian algorithm (linear sum assignment),[52] as detailed in Supporting Information, Section 3.2. Because labels are aligned to a reference split, splits with fewer clusters leave some labels unused, and the highest cluster ID in a split may exceed the number of clusters present in that split.

Cluster proportions are compositional, since the proportions of a subject sum to one across clusters. A configuration with $C$ clusters therefore provides $C - 1$ independent proportions. In particular, the two proportions obtained with k-means at $k = 2$ are complementary and yield identical p-values, so the comparison constitutes a single test rather than two.

## 2.8 Cluster-aware identification of discriminative features

Feature-level comparisons between the two groups were performed within clusters and at the subject level. For the subjects whose blood was passed through two flow channels, the platelets of both acquisitions were pooled under a single subject identifier, so that every subject contributes at most one observation per cluster. For each subject $s$, cluster $c$ and feature $f$, the value analyzed is the median of $f$ over all platelets of $s$ assigned to $c$, pooling the seven imaging positions along the channel.

Within each cluster, healthy volunteers and hemodialysis patients were compared for every feature using a two-sided Mann–Whitney U test. The resulting 57 p-values of a cluster were corrected for multiple comparisons with the Benjamini–Hochberg procedure at a false discovery rate of 0.05, applied separately within each cluster. A feature was declared significant in a split if it reached a corrected p-value $\leq 0.05$ in at least one cluster of that split; the number of the 18 splits in which this occurred is the quantity reported. The no-clustering baseline follows the same procedure with all platelets of a subject analyzed together.

A cluster containing platelets from only one of the two groups leaves nothing to compare. All features of such clusters were assigned a p-value of one, and the cluster was retained in the set of tests to which the correction was applied.

Because significance in any cluster suffices, a configuration with C clusters performs C tests per feature, against a single test for the no-clustering baseline. These tests are comparably powered but not independent; their dependence was quantified as the mean pairwise Spearman correlation between the per-cluster subject medians of a feature. This asymmetry is addressed in Section 2.8.1.

### 2.8.1 Control for the number of statistical tests

Two analyses were performed to separate the effect of the number of tests from genuine subpopulation-specific differences.

First, the Benjamini–Hochberg correction was applied in two variants, differing in the family of tests over which it operates. In the variant used in Section 2.8, referred to below as the correction applied separately within each cluster, the 57 p-values of each cluster are corrected independently, so that a configuration with 14 clusters performs 14 separate corrections rather than one correction over the 798 tests it actually performs. In the second variant, the correction applied jointly across all clusters, all tests of a split are corrected together. Because the correction becomes stricter as the number of tests grows, the joint variant removes the advantage that a configuration with more clusters would otherwise have.

Second, a subject-level label permutation test was carried out. Because clustering is performed without knowledge of the group or subject labels, the cluster assignments are unaffected by permuting them. For each split, the group labels of the subjects were permuted at random and the analysis of Section 2.8 repeated, leaving the dimensionality reduction, the clustering, the cluster sizes and the correlations among the features unchanged. Permutation was performed within each split, since the subject composition differs between splits, and $B = 200$ permutations were used. The same permuted labeling was applied to the clustered and to the baseline analysis, so that the number of features detected under clustering but not by the baseline could also be referred to a null distribution.

## 2.9 Implementation details

All experiments were conducted using Python 3.9 on a workstation equipped with an NVIDIA RTX 2080 Ti, 12 GB VRAM, 32GB RAM and an Intel i7-9700 processor. The Mask Scoring R-CNN model was implemented using the MMDetection framework,[28] and clustering was implemented using scikit-learn and leidenalg. Data preprocessing, feature extraction, and model evaluation were also performed within the Python ecosystem. Feature extraction was performed using the scikit-image, OpenCV and PyFeats libraries[53] in Python.

# 3 Results

This section presents the results of our clustering, and feature analysis.

## 3.1 Selection of clustering hyperparameters

We systematically select the clustering hyperparameters that control the granularity ($k$ for k-means and the resolution $r$ for Leiden) to maximize quality and stability of clustering, as explained in Section 2.7.1. We consider the hyperparameter values $k \in \{2, 3, \ldots, 20\}$ and $r \in \{0.1, 0.2, \ldots, 1.0\}$.

Clustering quality for k-means is assessed by the silhouette score which is shown in Figure 5(a). The clustering quality gradually decreases with increasing $k$, and $k = 2$ is selected to maximize the quality. For Leiden, clustering quality is evaluated by modularity and multi-criteria score $S(r)$ that are shown in Figure 5b, c. Based on the modularity, the knee point is determined as $r_{\text{knee}} = 0.3$ and the parsimonious search space as $\mathcal{R} = [0.3, 0.7]$. Then, the resolution that maximizes $S(r)$ for $r \in \mathcal{R}$ is selected as $r^* = 0.6$.

Clustering stability is assessed by ARI, whose average and standard deviation over pairs of distinct splits are shown for every considered hyperparameter in Figure 6. Both clustering methods exhibit multiple locally stable regimes. For k-means, the average ARI is maximum at $k = 2$ (which also results in maximum quality) and the lower bound (i.e., mean – standard deviation) of ARI is maximum at $k = 8$; hence, these two $k$ values are selected. For Leiden, the value of $r$ only slightly affects the clustering stability, and $r = 0.1$ is selected to maximize it.

Therefore, the systematic hyperparameter selection resulted in two configurations ($k = 2$ and $k = 8$) for k-means and two configurations ($r = 0.1$ and $r = 0.6$) for Leiden. The configurations with $k = 2$ and $r = 0.1$ have lower clustering granularity than the remaining two. The PMCRS design choices had limited influence on the selected resolution, which changed by at most one grid step across all settings examined and yielded 12 to 16 clusters in every case, well above the 2 to 4 obtained at $r = 0.1$ (Supporting Information, Section 3.1). The contrast between low- and high-granularity Leiden clustering reported in Sections 3.3 and 3.4 is therefore unaffected by the precise resolution selected.

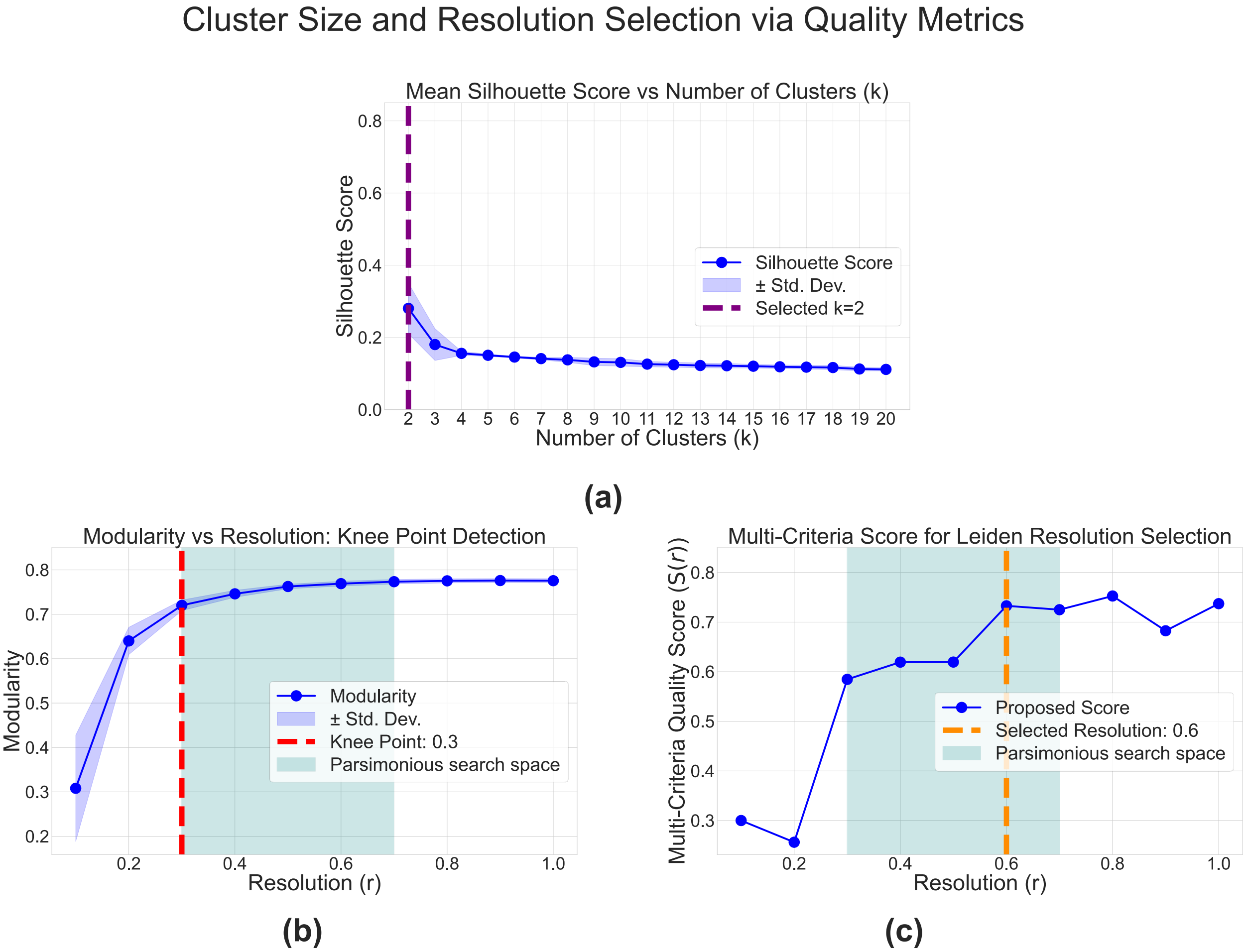

*Figure 5: Selection of clustering hyperparameters based on clustering quality. **(a)** For k-means, $k = 2$ is selected to maximize the clustering quality assessed by the silhouette score. For Leiden, first, **(b)** the parsimonious search space $\mathcal{R}$ is determined that starts with the knee point $r_{\text{knee}}$ and then **(c)** $r = 0.6$ is selected from $\mathcal{R}$ to maximize the quality assessed by the proposed multi-criteria score $S(r)$.*

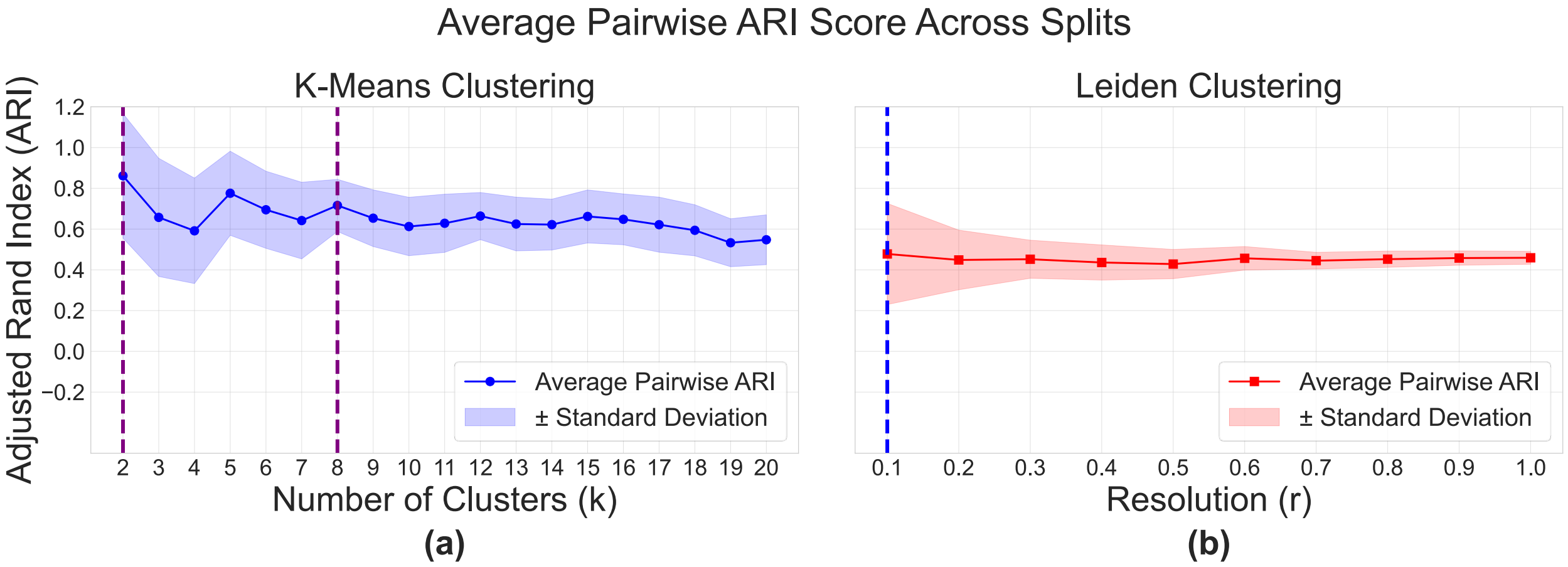

*Figure 6: Selection of clustering hyperparameters based on stability measured by the ARI (mean and standard deviation over distinct cross-validation splits). **(a)** For k-means, $k = 2$ leads to the highest average stability whereas $k = 8$ results in the highest lower bound. **(b)** For Leiden, $r = 0.1$ results in the highest average stability.*

## 3.2 Visual analysis of clusters

For visualization purposes, we selected the representative cross-validation split as the split with the highest average agreement with all other splits across all the clustering configurations, where the agreement is measured by ARI as explained in Section 2.7.1. Based on this criterion, split 14 was selected.

Figure 7 and Figure 8 show the clustering of the training set of the representative split for each of the four configurations as a 2D scatter plot. The 2D scatter plot was obtained by applying Uniform Manifold Approximation and Projection (UMAP)[54] to the PCA-reduced feature space. Prior to the UMAP projection, 50,000 samples were randomly selected to reduce computational complexity. The resulting two-dimensional embedding was used exclusively for visualization, with samples colored according to their previously assigned cluster labels. For selected clusters, platelets randomly sampled from each of the two groups are plotted. We observe that platelets from the two groups were sufficiently represented in all clusters. The clusters discovered by k-means (Figure 7) are more circularly symmetric than those discovered by Leiden (Figure 8), and have smoother boundaries. Some clusters discovered by Leiden with $r = 0.6$ (Figure 8 (b)) are small and lie in less dense regions of the embedding space. We observed that platelets from the same cluster look similar for both populations. In contrast, platelets from clusters that are far apart in the UMAP-reduced space look different from each other. Furthermore, platelets from different clusters that are close to each other in the UMAP-reduced space have varying degrees of similarity between them. The same visualization applied on the test set is provided in the Supporting Information (Figure S20).

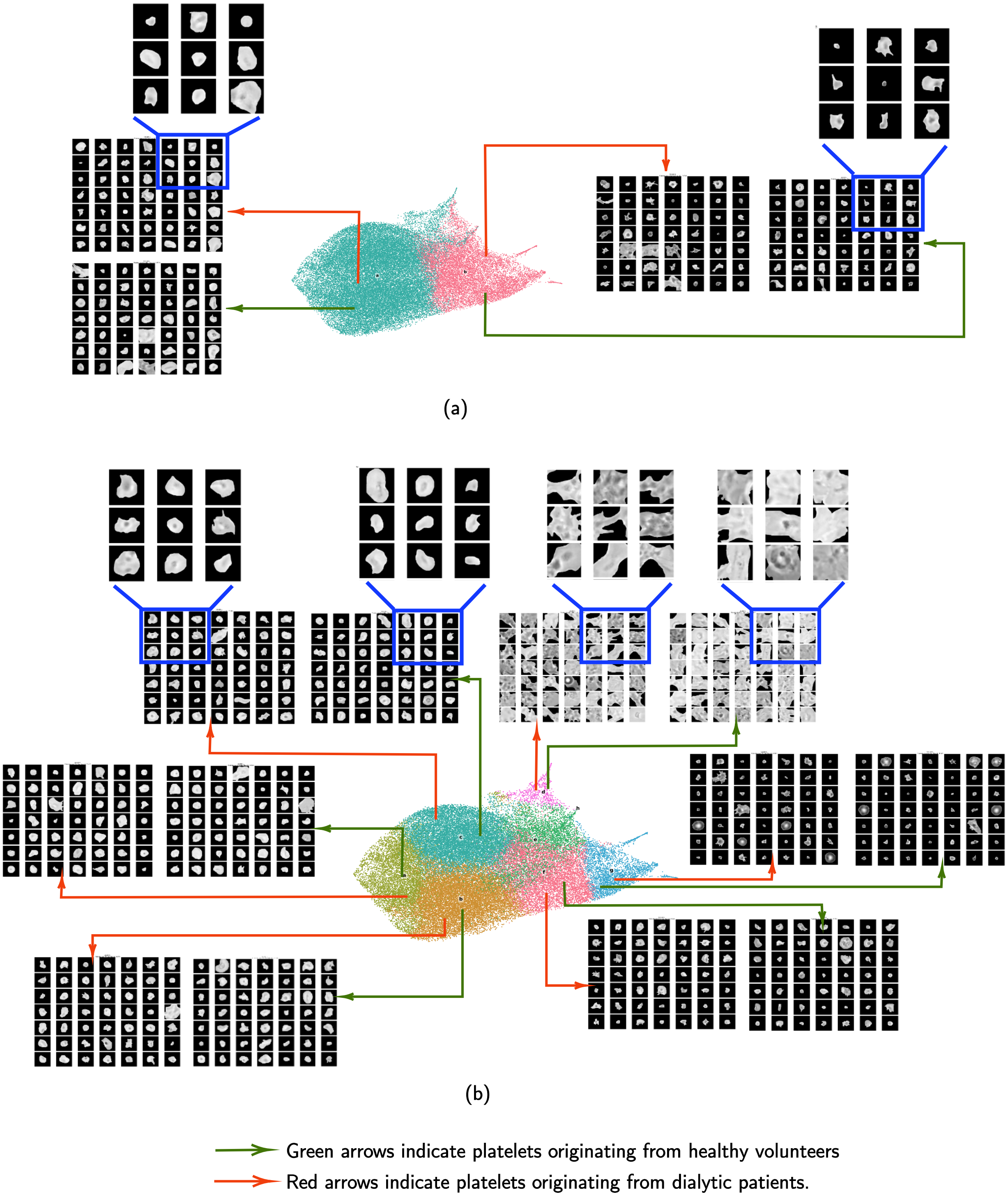

*Figure 7: Visualization of the k-means clustering of the training set of the representative split (split 14) for **(a)*** $k = 2$ *and **(b)*** $k = 8$. *For selected clusters, randomly selected platelets from both populations are displayed to illustrate representative morpho-textural profiles where green and red arrows indicate platelets originating from healthy and hemodialysis subjects, respectively.*

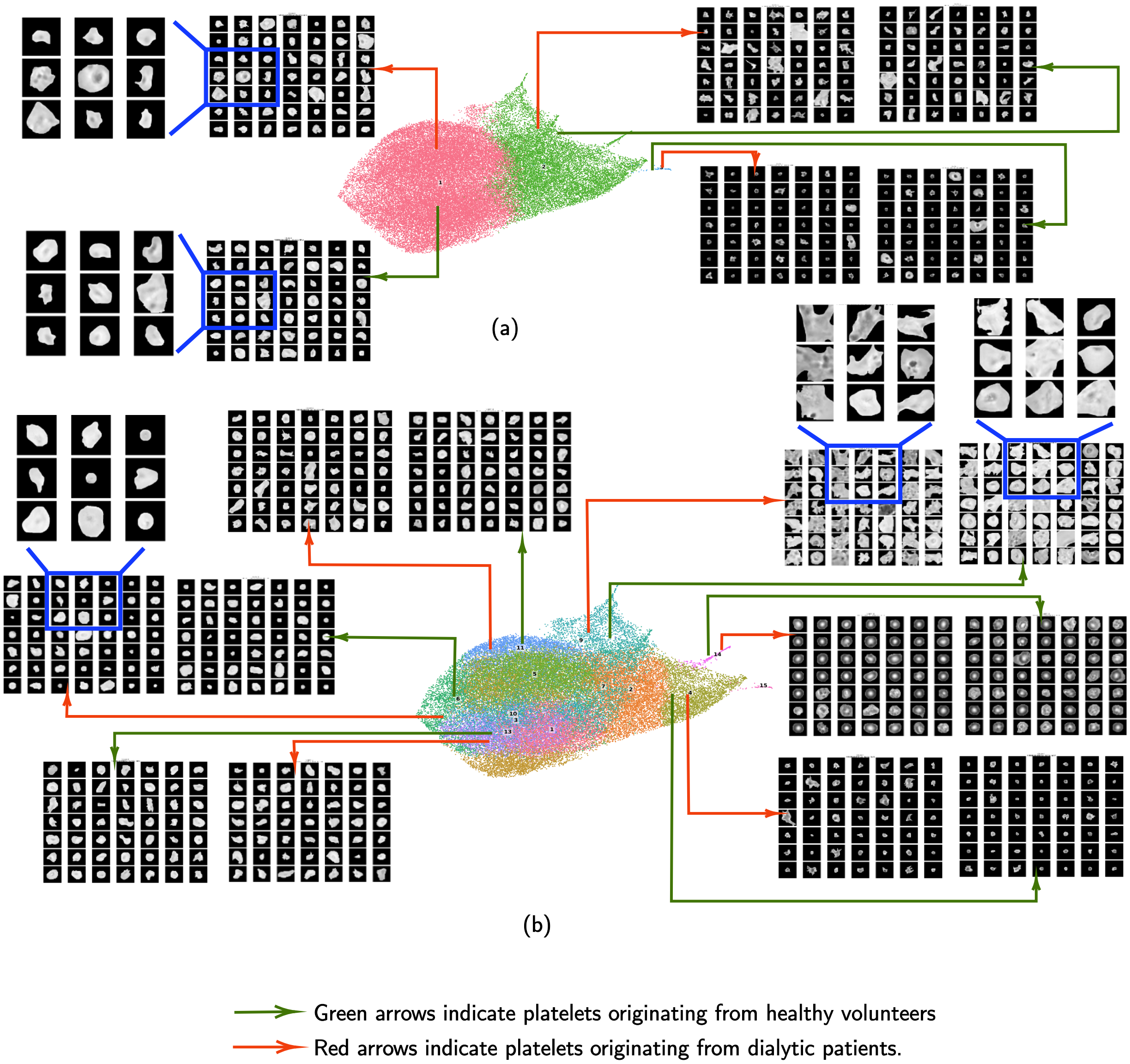

*Figure 8: Visualization of the Leiden clustering of the training set of the representative split (split 14) for (a) r=0.1 and (b) r=0.6. For selected clusters, randomly selected platelets from both populations are displayed to illustrate representative morpho-textural profiles where green and red arrows indicate platelets originating from healthy and hemodialysis subjects, respectively.*

## 3.3 Analysis of cluster proportions

For the representative split, for every subject, we compute the proportion of platelets that fall into each cluster. We then visualize the distributions of the proportions for every cluster and population the subjects belong to in Figure 9. Corresponding visualizations for all 18 resampled splits are provided in the Supporting Information (Figure S1 to Figure S18). Statistical differences in proportions were assessed using a two-sided Mann–Whitney U test applied to the subject-level cluster proportions. The p-values obtained for the clusters of a configuration were corrected for multiple comparisons with the Benjamini–Hochberg procedure at a false discovery rate of 0.05, applied over the clusters of that configuration within that split. A split was counted as significant when at least one cluster reached a corrected p-value of 0.05 or below. For k-means with $k = 2$ the two proportions are complementary and yield identical p-values, so the correction is applied to a single test rather than two (Section 2.7.1). Table S4 summarizes the resulting counts and the direction agreement for all four configurations. For the training set (parts (a–d) of Figure 9), among the four clustering configurations, k-means with $k = 2$ demonstrates a statistically significant difference between healthy volunteers and hemodialysis patients, whereas k-means with $k = 8$ has these differences in three of the eight clusters. Leiden exhibits such statistical differences between the two groups in two out of three clusters for $r = 0.1$, and in 6 of the 13 clusters present in the split for $r = 0.6$. For the test set (parts (e–h) of Figure 9), a statistically significant difference between the two groups is observed for k-means with $k = 2$ and in none of the clusters for the remaining three configurations.

Across the 18 splits, all four configurations reach significance in the training set in 17 or 18 splits, the two exceptions being Leiden with $r = 0.1$ in split 17, where the algorithm assigned essentially all platelets to a single community, and Leiden with $r = 0.6$ in split 4. In the test set the number of splits differs markedly between configurations: 14 for k-means with $k = 2$, 9 for Leiden with $r = 0.6$, 7 for Leiden with $r = 0.1$ and 5 for k-means with $k = 8$ (Figures S1–S18). Since cluster proportions are compositional (Section 2.7.1), k-means with $k = 2$ achieves this from a single independent proportion, whereas Leiden with $r = 0.6$ provides approximately thirteen. The configuration that transfers best to held-out subjects is therefore the one with the fewest opportunities to reach significance, so the comparison does not favor the low-granularity configuration through the number of proportions tested. Hence, statistical significance patterns observed in the training set do not necessarily apply to the test set, and k-means with $k = 2$ transfers to held-out subjects considerably more often than the other three configurations. However, the cluster proportions of this split remained stable across the training and test sets. For example, for Leiden with $r = 0.1$, in both the training and test sets, the first cluster contains more platelets of healthy volunteers than that of hemodialysis patients, the second cluster has the opposite trend, and the third cluster has much fewer platelets, representing mostly the outliers. Across the 18 splits, the direction of the difference in cluster proportions between the two groups (the sign of the healthy minus hemodialysis difference in median proportion) agreed between the training and test sets in 100% of clusters for k-means with $k = 2$, in 88.6% of clusters for k-means with $k = 8$, in 74.5% for Leiden with $r = 0.1$ and in 66.3% for Leiden with $r = 0.6$. Restricting to clusters containing at least 1% of the platelets of the split leaves this ordering unchanged (Table S4). The trends therefore persist on held-out subjects under low-granularity k-means clustering, and progressively less so under the other configurations.

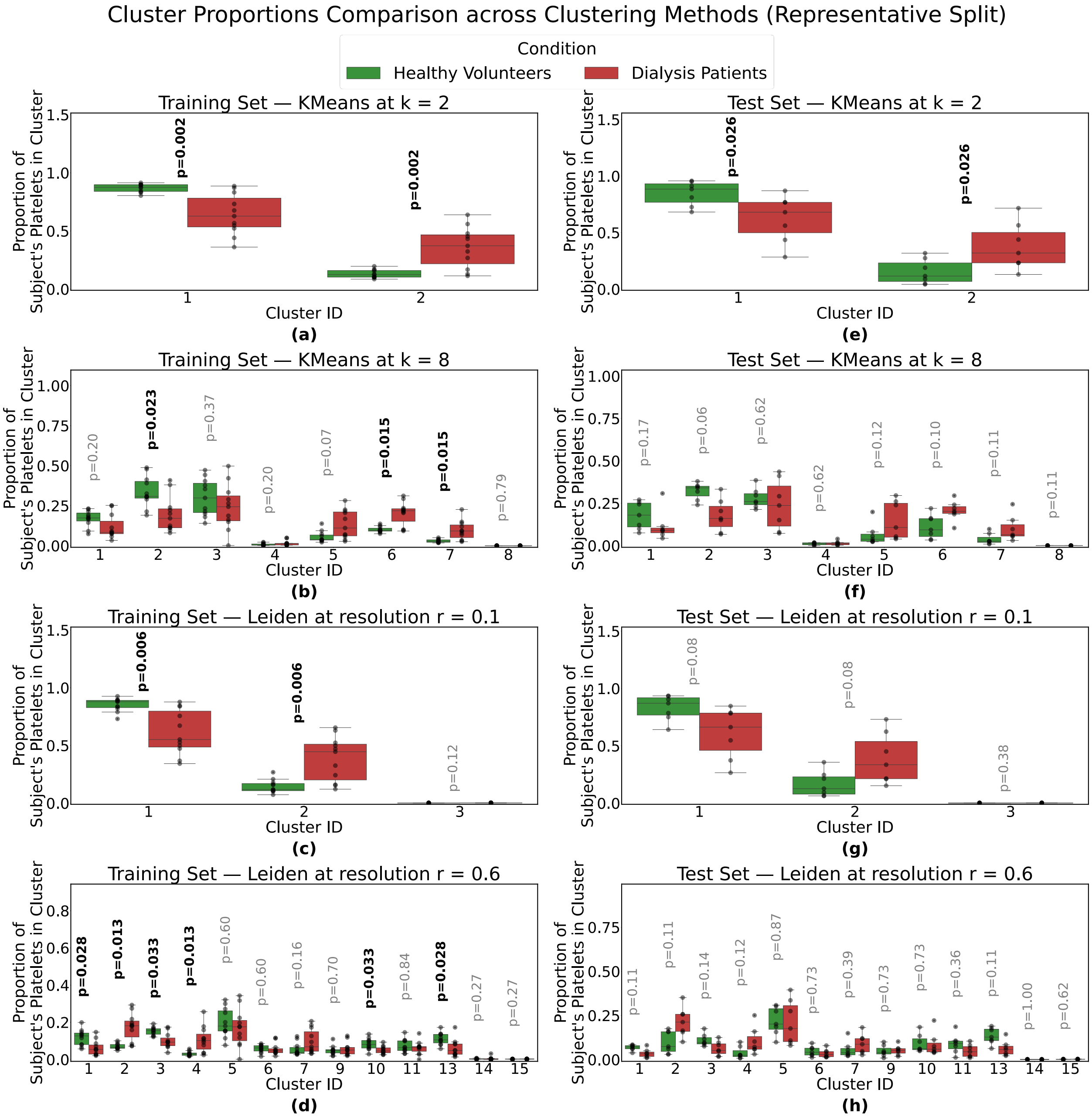

*Figure 9: Proportion of platelets originating from healthy and hemodialysis subjects within each cluster for the training set **(a–d;** n = 11 subjects per group**)** and test set (**e–h;** n = 7 subjects per group**)** for the four clustering configurations: k-means with **(a,e)** $k = 2$ and **(b,f)** $k = 8$, Leiden with **(c,g)** $r = 0.1$ and **(d,h)** $r = 0.6$. Values above each cluster are two-sided Mann–Whitney U p-values, Benjamini–Hochberg-corrected over the clusters of each configuration; bold indicates $p \leq 0.05$. Cluster IDs are aligned across splits; an ID may therefore be absent from a given split. In this split, k-means with $k = 2$ exhibits a statistically significant difference between healthy volunteers and hemodialysis patients in both the training and test sets, whereas the remaining three configurations exhibit such differences in some clusters in the training set and in none in the test set. Counts across all 18 splits are given in Section 3.3.*

## 3.4 Cluster-aware identification of discriminative platelet features

Across all configurations the clusters divide the platelets rather than the subjects: the median cluster contained platelets from every subject of the split, so that both groups were represented with 11 subjects each in the training set and 7 each in the test set. Each subject-level median was computed over a median of 1,813 platelets even at the finest granularity (Leiden with $r = 0.6$), against 28,661 for the no-clustering baseline, so these medians are stable at every granularity considered (Table S6). In a small number of splits, a cluster contained between one and five platelets in total and therefore drew from only one of the two groups. This occurred only under the high-granularity configurations: in five training and two test splits for k-means with $k = 8$, and in one test split for Leiden with $r = 0.6$, in each case affecting a single cluster accounting for less than 0.001% of the platelets of the split.

Figure 10 reports, separately for the training and test sets and for each configuration, the number of splits in which each feature significantly separates the two groups. Under the correction applied separately within each cluster, the frequency increases with clustering granularity, from 57 to 568 feature–split pairs in the training set and from 25 to 260 in the test set. Both high-granularity configurations exceed the no-clustering baseline (345 and 71), whereas k-means with $k = 2$ falls below it in both sets and Leiden with $r = 0.1$ in the training set. The frequencies obtained in the training set (part (a) of Figure 10) are generally higher than those obtained in the test set (part (b)).

This ordering follows in part from the number of tests performed, which ranges from two per feature for k-means with $k = 2$ to 14.0 for Leiden with $r = 0.6$ (Table S6). The per-cluster tests are not independent, the mean pairwise Spearman correlation between subject medians falling from 0.67 at the coarsest granularity to 0.35 at the finest (Table S6). All configurations nevertheless exceeded their own permutation null, with $p \leq 0.005$ in every case except k-means with $k = 2$ in the test set ($p = 0.025$), so the detected differences are not produced by the increased number of tests alone. When the correction was instead applied jointly across all clusters, the ordering changed, and it differed between the two sets: in the training set the no-clustering baseline detected the largest number of pairs (345, against 176 for Leiden with $r = 0.6$), whereas in the test set Leiden with $r = 0.6$ detected the largest number (139, against 71 for the baseline). Clustering therefore does not uniformly increase the number of discriminative features; in the test set, however, high-granularity clustering detected approximately twice as many as the analysis of all platelets together (Table 2).

Clustering changes not only how many features are detected but which ones. All results in this paragraph use the correction applied jointly across all clusters. Leiden with $r = 0.6$ recovered 41 feature–split pairs in the training set and 71 in the test set that the no-clustering baseline did not detect ($p = 0.005$ in both). K-means with $k = 8$ recovered 20 in the training set and 38 in the test set ($p = 0.005$ in both). The low-granularity configurations recovered essentially none: k-means with $k = 2$ recovered no pairs in the training set ($p = 1.000$) and 2 in the test set ($p = 0.154$), and Leiden with $r = 0.1$ recovered 3 in the training set ($p = 0.124$) and none in the test set ($p = 1.000$) (Figure 11). In the training set, the features recovered only under high-granularity clustering were predominantly morphological (Table S5), comprising Hu moments 1 to 3 (6 to 7 splits), eccentricity (7 splits), radial variance (4 splits) and perimeter (3 splits) for Leiden with $r = 0.6$. K-means with $k = 8$ recovered the Hu moments, eccentricity and radial variance in fewer splits, and did not recover perimeter or orientation. In the test set, the recovered pairs were distributed over 34 features, none exceeding 3 splits, and were predominantly textural. Comparing the total count of each feature across configurations rather than split by split shows the same division more directly (Figure 10; Figure S19 for the correction applied jointly across all clusters). Eccentricity, Hu moments 1 to 3 and radial variance reach significance in none of the 18 training splits for the no-clustering baseline and in 10 to 17 splits under both high-granularity configurations, with Hu moment 0 and perimeter reaching 9 and 8 splits under Leiden with $r = 0.6$. Conversely, area, the GLDS descriptors, GLRLM run percentage and the GLCM contrast and inverse difference moment are detected in 9 to 11 training splits without clustering but in fewer splits under every clustering configuration and under both corrections.

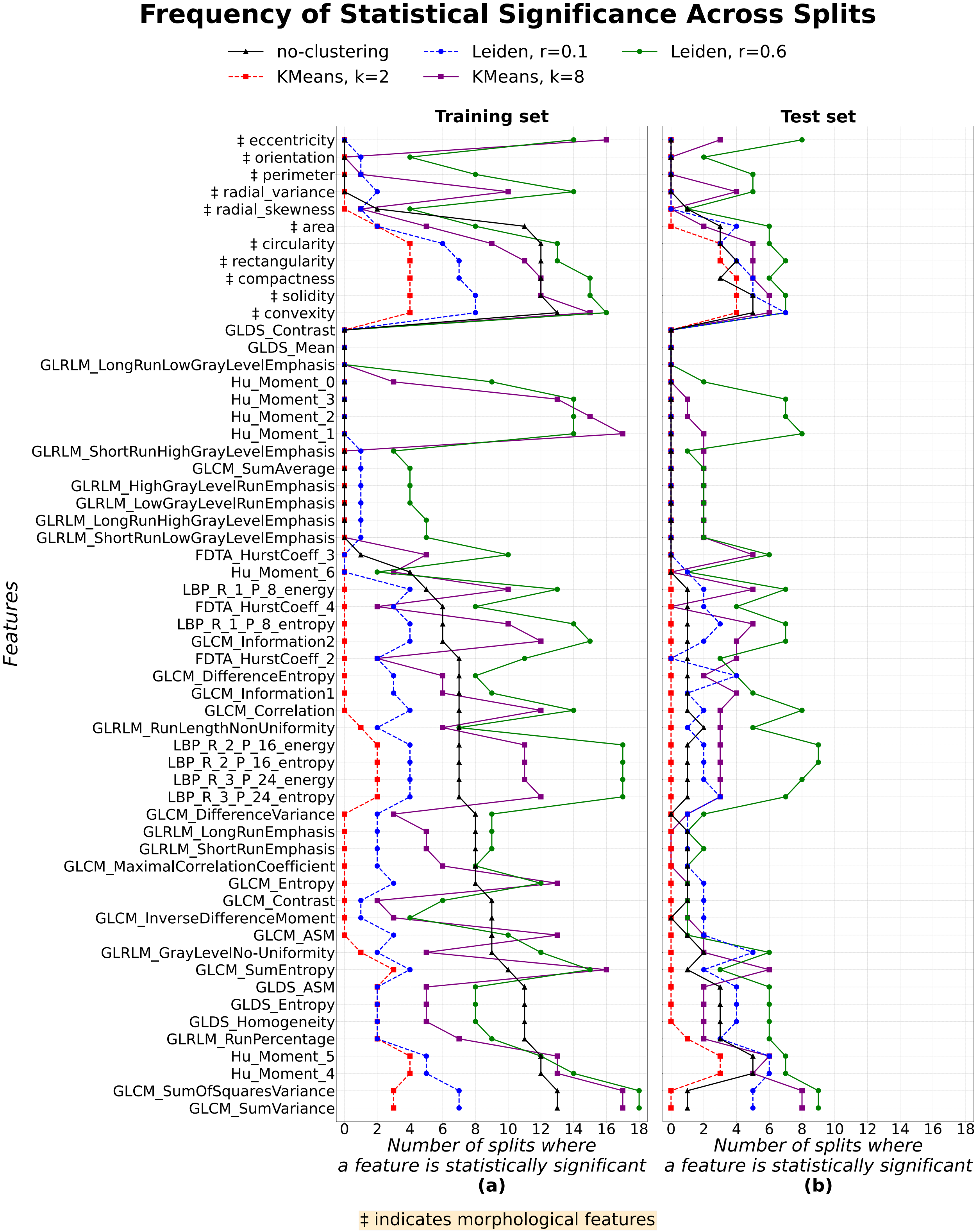

*Figure 10: Frequency of statistically significant features across 18 cross-validation splits for **(a)** the training set and **(b)** the test set (Mann–Whitney U test with FDR (False Discovery Rate) correction, $p \leq 0.05$), evaluated for the four clustering configurations: k-means with $k = 2$ and $k = 8$, Leiden with $r = 0.1$ and $r = 0.6$ as well as the baseline “no-clustering”. Each value indicates the total number of splits in which a feature was significantly different*

*between the two groups. In clustering-based configurations, particularly higher-resolution settings, more features exhibit a higher frequency than the no-clustering baseline. This partly reflects the greater number of tests performed by configurations with more clusters; see Section 2.8.1 and Figure S19.*

| Set | Configuration | Avg. Number of Clusters | Corrected within each cluster | | | | Corrected across all clusters | | | |
|---|---|---|---|---|---|---|---|---|---|---|
| | | | Detected | Null Mean | Null 95th | *p* | Detected | Null Mean | Null 95th | p |
| train | no-clustering | 1.00 | 345 | 4.7 | 29.1 | 0.005 | **345** | 4.7 | 29.1 | 0.005 |
| | k-means, k = 2 | 2.00 | 57 | 3.8 | 17.0 | 0.005 | 32 | 1.8 | 11.0 | 0.005 |
| | Leiden, r = 0.1 | 3.06 | 148 | 6.1 | 25.1 | 0.005 | 77 | 1.7 | 12.0 | 0.005 |
| | k-means, k = 8 | 8.00 | 412 | 11.7 | 39.1 | 0.005 | 117 | 1.2 | 8.0 | 0.005 |
| | Leiden, r = 0.6 | 14.00 | 568 | 22.2 | 59.1 | 0.005 | 176 | 1.4 | 8.0 | 0.005 |
| test | no-clustering | 1.00 | 71 | 5.8 | 30.0 | 0.005 | 71 | 5.8 | 30.0 | 0.005 |
| | k-means, k = 2 | 2.00 | 25 | 5.6 | 21.0 | 0.025 | 20 | 2.7 | 14.0 | 0.020 |
| | Leiden, r = 0.1 | 3.06 | 111 | 8.4 | 29.0 | 0.005 | 32 | 2.5 | 17.0 | 0.010 |
| | k-means, k = 8 | 7.78 | 148 | 17.7 | 45.1 | 0.005 | 70 | 2.3 | 14.0 | 0.005 |
| | Leiden, r = 0.6 | 14.00 | 260 | 30.1 | 67.1 | 0.005 | **139** | 2.2 | 18.0 | 0.005 |

*Table 2: Number of feature–split pairs in which a feature significantly separated the two groups, summed over the 57 features and the 18 cross-validation splits (maximum 1026), for the two corrections described in Section 2.8.1. Null Mean and Null 95th give the mean and 95th percentile of the distribution obtained over $B = 200$ subject-level label permutations, and $p$ the corresponding permutation p-value, whose smallest attainable value is 0.005. Cluster counts are averaged over the 18 splits.*

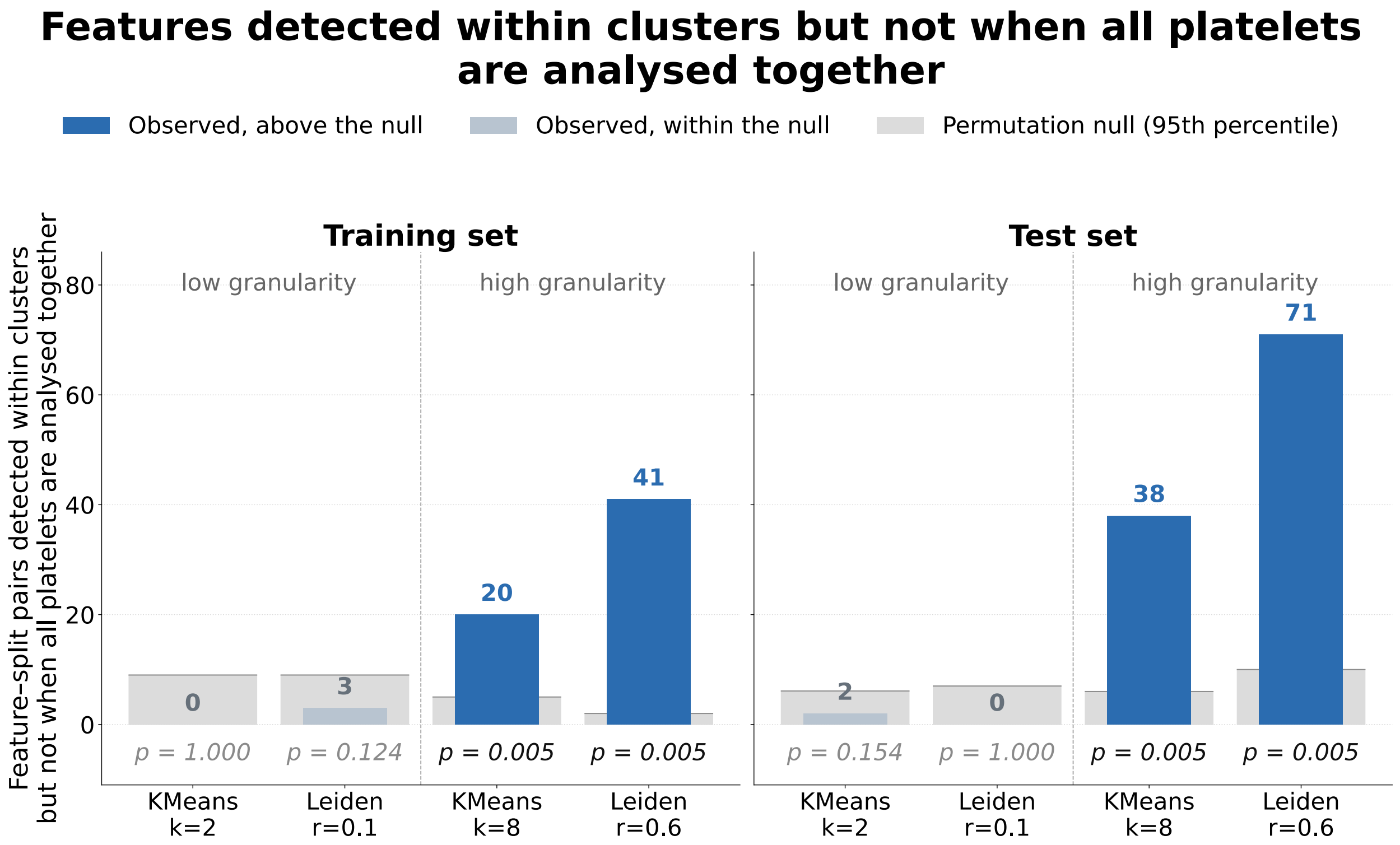

*Figure 11: Number of feature–split pairs detected within clusters but not when all platelets are analyzed together, for the four clustering configurations in the training and test sets (Benjamini–Hochberg correction applied jointly across all clusters, $p \leq 0.05$). The grey region gives the range reached under subject-level label permutation, up to the*

*95th percentile of the null distribution; bars exceeding it are shown in dark blue and those within it in pale blue, with the permutation p-value below each configuration. Only the high-granularity configurations recover more than label permutation produces.*

# 4 Discussion

We first consider whether the subpopulations themselves transfer to unseen subjects before examining the differences between the two groups. Under k-means clustering, the proportions of the two groups in individual clusters remained consistent between the training and test sets in 100% of clusters at $k = 2$ and in 88.6% at $k = 8$ (Section 3.3). Since the clustering of the test set is performed by a model learned from a training set of completely distinct subjects, this indicates that the k-means subpopulations generalize to new data. Leiden clustering showed lower consistency, in 74.5% of clusters at $r = 0.1$ and 66.3% at $r = 0.6$. This may reflect the different label-transfer rules used for the two methods: k-means assigns held-out platelets by the same nearest-centroid criterion that defines its clusters, whereas Leiden community assignments are propagated by a nearest-neighbor classifier that does not reproduce the community detection itself. The composition of the Leiden subpopulations is therefore better regarded as descriptive of the training set than as reproducible on unseen subjects.

The cluster proportions also show that the differences detected between healthy volunteers and hemodialysis patients depend on clustering granularity. With the simplest clustering configuration (k-means with $k = 2$), the proportions were significantly different between the two groups in both the training and test sets, indicating that low-granularity clustering captures broad differences in platelet composition between the groups. The remaining three configurations (k-means with $k = 8$ and Leiden clustering with $r = 0.1$ and $r = 0.6$) reached significance in the test set in 5 to 9 of the 18 splits, despite providing between two and thirteen independent proportions against the single proportion available at $k = 2$. Finer-grained clusters thus reveal additional platelet subpopulations, whose differences between the two groups are more specific and therefore less consistently detected. Simple, low-granularity clustering is best suited to detecting robust differences in cluster composition between the groups, while higher-granularity clustering is better suited to exploring detailed platelet heterogeneity.

At the feature level, the ability of individual features to distinguish healthy volunteers from hemodialysis patients likewise depends on the clustering configuration (Section 3.4). Compared with the no-clustering baseline, high-granularity clustering detected significant features in more splits in both training and test sets, and the number of detections increased with granularity across the clustering configurations. Part of this increase is due to the number of tests performed, since a configuration with more clusters evaluates each feature once per cluster. When this is accounted for, by applying the correction jointly across all clusters and by referring each configuration to its own label-permutation null, the contribution of clustering becomes more specific: its value lies not in detecting more differences overall (no-clustering detects the most features in the training set, high-granularity clustering in the test set) but in detecting different ones.

High-granularity clustering provides access to differences that an analysis without clustering does not reach at all. Leiden clustering at $r = 0.6$ recovered substantially more feature–split pairs than the no-clustering baseline detected on its own, in the training and in the test set, and far beyond what label permutation produces, whereas the low-granularity configurations recovered none. In the training set, these features were eccentricity, several Hu moments, radial variance, and perimeter. Eccentricity, Hu moments 1 to 3 and radial variance are the clearest case: they do not reach significance in any of the 18 training splits when all platelets are analyzed together, and reach it in 10 to 17 splits under both high-granularity configurations. This supports the interpretation that these features capture localized shape differences confined to particular platelet subpopulations and averaged away when all platelets are pooled. Conversely, area, GLRLM run percentage and the GLCM contrast and inverse difference moment were detected in more splits without clustering than under any clustering configuration, and under both corrections, indicating differences distributed across the whole population that are best detected when all platelets are analyzed together.

Taken together with the cluster-proportion results, this indicates that granularity determines not only which differences are visible but at which level they appear. Low-granularity clustering yields proportion differences that transfer to held-out subjects across most resampled splits, but reveals no additional feature-level differences beyond those already found by analyzing all platelets together. High-granularity clustering yields proportion differences that transfer less consistently, but reveals a distinct set of subpopulation-specific features. The two granularities are therefore complementary rather than competing, and neither alone fully characterizes the difference between the two groups.

The differences observed between the two groups could have a biological basis. The altered morphological parameters and platelet texture observed by phase-contrast microscopy after spreading in dialyzed patients may reflect an impaired functional coupling between the actin cytoskeleton, focal adhesion complexes and integrin αIIbβ3. Platelet spreading on fibrinogen is an αIIbβ3-dependent process that involves tight cell–substrate contacts enriched in talin and vinculin and requires actin remodeling.[55] This remodeling involves WDR1 (AIP1), a cofilin partner.[56] In WDR1-hypomorphic mouse platelets, actin turnover is markedly impaired and talin fails to redistribute to the cytoskeleton after activation, resulting in defective αIIbβ3 activation.[57] WDR1-deficient platelets also adhere and spread poorly on fibrinogen and show impaired clot retraction; during spreading, WDR1 translocates to the cytoskeleton together with cofilin-1, and in its absence F-actin remains largely peripheral and fails to attach to focal adhesions.[58] Importantly, WDR1 is reduced in platelets from uremic patients, and this reduction appears to involve post-transcriptional regulation by microRNAs, including miR-19b, which is increased in uremic platelets.[59] A WDR1 defect does not necessarily imply a global reduction in F-actin: abundant but poorly remodeled actin may remain peripheral and poorly connected to adhesion complexes, as described in WDR1-deficient platelets,[58] and could thereby alter the distribution of optical mass and produce an abnormal texture in phase-contrast images. This hypothesis is compatible with previous imaging data obtained by digital holographic microscopy, in which platelets from dialyzed patients displayed a higher optical height than those from healthy volunteers, indicating reduced spreading.[17] If this mechanism holds, it would involve proteins functionally linked to WDR1, including cofilin-1 and its phosphorylation state, talin-1, kindlin-3, paxillin, FAK and integrin αIIbβ3, as well as α-granule proteins such as P-selectin/CD62P, platelet factor 4 and von Willebrand factor, whose release could influence the apparent optical density and architecture of spread platelets. These proteins were not assessed in the present study and should be regarded as candidates for prospective investigation. Finally, hemodialysis modifies the platelet proteome to a greater extent than uremia alone,[60] and the secretome of platelets from hemodialysis patients shows enhanced release of proteolytic enzymes and a pro-fibrotic profile.[61] These data support the view that platelet texture observed by phase-contrast microscopy may represent an integrated phenotype reflecting multiple molecular alterations rather than a single isolated defect.

This study has some limitations. First, although circular cross-validation was used to mitigate subject-level bias, the cohort is relatively small, and the resampled splits are not independent, since adjacent rotations share most of their subjects. The number of splits in which a feature is significant should therefore be read as a measure of the strength of the evidence in this cohort rather than as a replication rate. Second, the impact of the feature reduction and clustering methods on the results can be analyzed given the wide variety of such methods available in the literature.

Future work may include a larger and more diverse cohort to improve external validation. It would also be useful to test nonlinear dimensionality reduction methods and deep feature representations, which may capture more complex aspects of platelet morphology than the handcrafted features used here. In addition, analyzing combinations of features, rather than individual features, may further clarify how platelet characteristics differ between the two groups. Because phase contrast converts optical path differences into intensity, the textural differences detected here may partly reflect differences in platelet optical height. Quantitative phase imaging by digital holographic microscopy, as applied to spread platelets from dialyzed patients,[17] could measure optical height directly and test this relationship. Beyond hemodialysis, the method developed in this work could be used to explore other conditions in patients with cardiovascular risk factors or hematological disorders. Our approach could also be used to analyze the effect of the various known antiplatelet therapies on subtle changes in platelet characteristics, or to study the effect of new therapeutic molecules.

# 5 Conclusion

This study presents an end-to-end computational framework for platelet segmentation, feature extraction, and unsupervised analysis of platelet morphological and textural features in a clinical context. Applied to phase-contrast microscopy images of platelets from hemodialysis patients and healthy volunteers, the framework discovers platelet subpopulations without knowledge of the diagnosis, and these subpopulations differ between the two groups on subjects not used to define them.

Our findings indicate that hemodialysis patients and healthy volunteers differ in how their platelets are distributed across subpopulations. Low-granularity clustering (k-means with $k = 2$) yields proportions that differ between the two groups on held-out subjects in 14 of the 18 resampled splits. High-granularity clustering, in contrast, reveals differences confined to particular subpopulations, which are not detected when all platelets are analyzed together. Leiden clustering with $r = 0.6$ recovered the most such differences, in both the training and test sets. Some differences distributed across the whole population, however, are better detected without clustering. The clustering granularity therefore determines not only which differences between the two groups become visible but also the level at which they appear, and the two levels are complementary rather than competing.

The altered morphology and texture of platelets from hemodialysis patients, observed after the platelets had adhered and spread on the channel surface, may reflect impaired actin remodeling and its coupling to the adhesion machinery. This is consistent with the reduced WDR1 reported in uremic platelets. Platelet appearance in phase-contrast images may therefore represent an integrated phenotype of multiple molecular alterations, and the associated proteins are candidates for prospective investigation.

Overall, these results support subpopulation-level analysis for biomarker discovery from platelet images. The framework discovers subpopulations without disease labels, selects their granularity systematically, and evaluates every finding on unseen subjects. Although it has so far been applied only to platelets from hemodialysis patients, none of these steps are specific to this condition or to platelets. It may therefore also be applicable to other conditions, such as cardiovascular disease, to evaluating the effect of treatments on cell morphology, and to cell types other than platelets, all of which remain to be tested in larger, independent cohorts.

# 6 Supporting Information

Supporting Information is available from the author upon request.

# 7 Acknowledgements

This work was supported by the Walloon Government of Belgium (E3DPLTS 2110220) and by the Eureka program (European project).

# 8 Conflict of Interest

The authors declare no competing interests.

# 9 Data Availability Statement

The code implementing the feature extraction, PMCRS resolution selection, and clustering analyses reported in this study will be made openly available in a public repository upon acceptance of the manuscript. The imaging data cannot be shared owing to patient privacy restrictions.

# 11 Table of Contents

Platelets from hemodialysis patients and healthy volunteers are segmented in microscopy images, described by shape and texture, and grouped into subpopulations without using the diagnosis.